\documentclass[a4paper,12pt]{article}

\usepackage{amsmath}
\usepackage{amssymb}
\usepackage{amsthm} 
\usepackage[T1]{fontenc}
\usepackage[bf,small,tableposition=top]{caption}
\usepackage{subfig}
\usepackage{setspace}
 \usepackage{multirow}
\usepackage{graphicx}
\usepackage{epstopdf}
\usepackage{array}
\usepackage{lscape}
\usepackage{booktabs,caption,fixltx2e}
\usepackage[flushleft]{threeparttable}
\usepackage{rotating}
\usepackage{natbib}
\usepackage{mathtools}
\usepackage{stmaryrd}
\usepackage{textcomp}

\theoremstyle{plain}

\newcommand\Pb[1]{\left(#1\right)}
\newcommand\Sb[1]{\left[#1\right]}

\begin{document}

\begin{center}
 \Large\bf{On the computation of optimal accelerated life-testing experiments using a sequential variable neighborhood search algorithm}
\end{center}
\begin{center}
\bf {\footnotesize  Maria P. Vargas Fierro$^1$, Chien-Tai Lin$^2$ and Ritwik Bhattacharya$^2$}
\end{center}
 \begin{center}
\textit{\scriptsize $^1$Department of Mathematical Sciences, University of Texas at El Paso El Paso, TX, USA}\\
 
\textit{\scriptsize $^2$Department of Mathematics, Tamkang University, New Taipei City, Taiwan\\}

 \end{center}

\begin{abstract}
This article introduces a metaheuristic-based sequential variable neighborhood search (seqVNS) algorithm to compute optimal or near-optimal accelerated life-testing (ALT) experiments. A progressive first-failure censoring mechanism is employed in the ALT setup, making the optimization problem NP-hard. Three alphabetical optimal criteria, that is, A-, D-, and V-optimal, and the variance of the unknown model parameter estimator have been used to formulate the optimal design problem. The proposed seqVNS algorithm yields the same optimal design as a complete search method (CSM) when the number of groups is small. The performance of the seqVNS algorithm is compared through the CPU time (in seconds) spent on computation, and a significant gain in CPU time has been noticed over the CSM. However, when the number of groups is large, the seqVNS provides optimal or near-optimal designs within a reasonable computation time. An extensive numerical study has been conducted to illustrate the proposed seqVNS algorithm. 
\end{abstract}


\section{Introduction} \label{sec1}

Global competition, rapid technological advancements, and increasing consumer expectations have made the production of high-quality goods more critical than ever.  As more manufacturers enter the market, consumers increasingly demand products that are not only of high quality but also durable. To remain competitive, manufacturers-particularly in industries such as computers, automobiles, and electronics-often offer attractive warranties on product life-times.  Designing a cost-effective warranty requires a thorough understanding of product failure-time distributions, which is typically obtained through reliability life-testing experiments conducted prior to market release. Reliability is commonly defined as the probability that a product will perform its intended function adequately under specified operating and environmental conditions for a given period of time. \cite{Condra:1993} emphasizes that reliability can be understood as \textquotedblleft quality over time\textquotedblright. If actual reliability falls short of expectations, post-sale costs for manufacturers can become substantial. Therefore, accurate reliability evaluation is essential to establish realistic warranty periods, reduce post-sale costs, and enhance the manufacturer’s reputation.  During the product design phase, reliability analysis plays a crucial role in determining whether a product meets the performance, safety, and regulatory requirements. If these standards are not met, improvements must be made before the product is introduced to the market. For highly reliable products, obtaining failure data under normal operating conditions can be difficult and time-consuming. As a consequence of that, manufacturers often employ accelerated life-testing (ALT) methods, including multi-level stress experiments with censoring mechanisms, to reduce both time and cost.  In such experiments, products are subjected to elevated stress levels, such as increased temperature, pressure, voltage, or load that exceed normal usage conditions. This accelerates failures and enables efficient estimation of product reliability. Common censoring schemes include Type-I, Type-II, and hybrid censoring. However, due to the limitations of these schemes, alternative censoring approaches have gained popularity. These newer schemes can reduce both the experiment duration and the number of test units required. Some also allow for the removal of items before the final termination time, while still providing reliable estimates of model parameters. One such approach is progressive censoring (see \citet{Cohen:1963}). Optimizing the design of life-testing and accelerated life-testing experiments has been a central focus of reliability design research. Although several works have addressed traditional life-testing experiments (see  \citet{Bhattacharya:2016}), ALT setups still lack optimization methodologies. To cite some examples in ALT setups, \citet{BhattacharyaRitwik2020Molp} on multi-criteria-based optimal life-testing plans under hybrid censoring scheme, \citet{LinChien-Tai2023Siao} on optimum life-testing plans with joint progressive Type-II censoring scheme, \citet{Ng:2007}  on optimal sample size allocation for multiple levels of stress, \citet{Meekeretal:1978} on theory for optimum accelerated censored life-tests for Weibull and extreme value distribution, \cite{Ng:2017} on optimal experimental plan for multi-level stress testing with Weibull regression under Progressive Type-II censoring, and \cite{Lin:2025} on optimal experimental plan for multi-level stress testing with log-location-scale regression under progressive Type-II censoring.\\

This article introduces a meta-heuristic-based algorithm for designing multi-level stress testing under a first-failure progressive Type-II censoring scheme. \citet{WuandKus:2009} first introduced this variant of progressive censoring. The first-failure censoring scheme represents a specialized adaptation of traditional progressive censoring, designed specifically for group-based testing scenarios. In this approach, test units are divided into multiple groups, and only the first failure within each group is recorded; the remaining units in that group are removed from the test immediately. Unlike standard progressive censoring, where removals occur after each observed failure across all units, this scheme focuses exclusively on the first failure within each predefined group. This work investigates the optimal allocation for the log-location-scale extreme-value distribution based on the first-failure Type-II progressive censored samples. Numerical studies, evaluated in terms of objective value and computational time, demonstrate that the proposed meta-heuristic algorithm achieves optimal design in less computer time than complete search. Consider the ordered stress levels $x_1 < x_2 < \cdots < x_k$ in a multi-level stress experiment.  For each $i = 1,2,...,k$, $n_i$ independent groups, each with $h$ items, are assigned to be tested at the stress level $x_i$, with $\sum_{i = 1}^{k} n_i = N$, and the total number of items is $Nh$.  At each stress level $x_i$,  only $m_i$ failure times are observed, with the total number of observed failures being $\sum_{i = 1}^k m_i = M$.  Specifically, after the first failure is observed, $R_{i,1}$ randomly chosen groups from the remaining $n_i -1$ live groups with the observed failure group are removed from the experiment. At the time of the second failure $R_{i,2}$ groups randomly chosen from the surviving $n_i - 2 - R_{i,1}$ are removed, continuing the process sequentially.  Finally, at the time of the $m_{th}$ failure all remaining groups given by $R_{i,m} = n_i - m_i - \sum_{j=1}^{m-1} R_{i,j}$ are removed from the experiment. The design of the multi-level experiment under first-failure Type-II progressive censoring with fixed $N$ and $M$ requires the specification of $n_i > 0$, $m_i > 0$ and $R_{\cdot, m_i}$'s such that $R_{i,1}+R_{i,2}+\cdots+R_{i,m_i} = n_i - m_i$ for $i=1,\cdots,k$. Let us define the set of all admissible censoring schemes is as follows
$$ \mbox{CS}(N,M) = \bigg\{\scriptstyle (n_i, m_i, \mathbf{R}_i=(R_{i,1}, \dots,R_{i,m_i}),\ i=1,\dots,k)\mid \sum_{i=1}^k n_i = N,\ \sum_{i=1}^k m_i = M,\ \sum_{j=1}^{m_i} R_{i,j} = n_i - m_i\bigg\}.$$Note that the number of admissible censoring schemes under first-failure censoring increases with $N$ and $M$. Therefore, developing an efficient method for determining the optimal censoring scheme is essential. As a result, optimizing a suitable objective function over $\mbox{CS}(N, M)$ often becomes an NP-hard (Non-deterministic Polynomial-time hard) problem (see Hochba, 1997).
Therefore, developing an efficient optimization algorithm for computing the optimal censoring scheme and hence optimal ALT is essential. \\

\citet{Bhattacharya:2020} employed a meta-heuristic algorithm based on the variable neighborhood search (VNS) for a progressive Type-II censoring life-testing experiment to find the optimal censoring scheme. They found that for small sample sizes, the algorithm produced exactly the same solution as the complete search (CS) algorithm but with a lower computational time. For larger sample sizes, the VNS approach yielded optimal or near-optimal solutions in reasonable computational time, making it especially useful in such settings; as sample size increases, the computational cost of the exhaustive search grows exponentially, widening the time gap between the two optimization methods. For the first failure Type-II progressive censoring scheme in ALT setups, this article proposes a newly developed algorithm called the sequential variable neighborhood search (seqVNS) algorithm, which applies the VNS algorithm sequentially at each stress level and concatenates the solutions obtained at each level to generate the final optimal design. The seqVNS demonstrates that it attains optimal or near-optimal designs with lower computational time (CPU time) than the complete search approach, and that this difference becomes increasingly significant as $N$ grows.\\

The rest of this article is organized as follows. Section 2 describes the statistical model and the estimation procedure of the model parameters in the ALT setup. Section 3 focuses on detailed description on the optimal design problem. We define seqVNS in this section and provide a pseudo code. We provide an extensive numerical study in Section 4, and finally, made some concluding remarks in Section 5. 

\section{The model}\label{Intro}
Suppose that we have a progressively Type-II first-failure sample at each stress level $x_i$ from a multi-level stress experiment. The lifetime of the test unit is assumed to follow a log-location scale distribution with the cumulative distribution function (CDF) given by
\begin{equation*}
	F_i(y;\mu_i,\sigma) = \Phi \bigg(\frac{y-\mu_i}{\sigma}\bigg),
\end{equation*}and the corresponding probability density function (PDF) can be expressed as
\begin{equation*}
	f_i(y)=\frac{1}{\sigma}\phi\bigg(\frac{y-\mu_i}{\sigma}\bigg),
\end{equation*}where $\Phi(\cdot)$ and $\phi(\cdot)$ represent the standard location-scale CDF and PDF, respectively.  The location parameter is defined as
\begin{equation*}
	\mu_i=\mu(x_i) = \beta_0 + \beta_1x_i,
\end{equation*}and $\sigma$ is the unknown scale parameter.  Here, the regression parameters $\beta_0$ and $\beta_1$ are unknown and required to be estimated from the observed data, while the scale parameter $\sigma$ is assumed to be independent of the stress levels. Under the location-scale model, the joint PDF for the observed data $y=(y_1,y_2,...,y_k)$ with $y_i=(y_{i,1},y_{i,2},\dots,y_{i, k})$ from the experiment is given by
\begin{equation}\label{likelihood}
	L(\beta_0,\beta_1,\sigma)= \prod_{i=1}^kc_ih^{m_i}\left\{\prod_{j=1}^{m_i} f_i(y_{i,j})[1-F_i(y_{i,j})]^{h(R_{i,j}+1)-1} \right\},
\end{equation}where $c_i$ represents the normalizing constant, defined as
\begin{equation*}
	c_i = n_i(n_i-R_{i,1}-1)\dots(n_i-\sum_{j=1}^{m_i-1}R_{i,j}-m_i+1).
\end{equation*} Note that, by letting $h=1$, Eq. (\ref{likelihood}) reduces to the joint PDF under progressice Type-II censoring in ALT setup (ADD PC ALT reference )
\begin{equation*}
	L(\beta_0,\beta_1,\sigma)= \prod_{i=1}^kc_i\left\{\prod_{j=1}^{m_i} f_i(y_{i,j})[1-F_i(y_{i,j})]^{(R_{i,j})} \right\}.
\end{equation*}Again, by letting $n^*_i= n_ih$ and $R^*_{i,j}=h(R_{i,j}+1)-1$, one can rewrite the joint PDF in Eq. (\ref{likelihood}) to be
 \begin{equation}\label{likelihoodALT}
	L(\beta_0,\beta_1,\sigma)= \prod_{i=1}^kc^*_i\left\{\prod_{j=1}^{m_i} f_i(y_{i,j})[1-F_i(y_{i,j})]^{R^*_{i,j}} \right\},
\end{equation}where $c^*_i$ represents the normalizing constant, defined as
\begin{equation*}
	c^*_i=n^*_i(n^*_i - R^*_{i,1} -1)\dots(n^*_i - \sum_{j=1}^{m_i-1}R^*_{i,j}-m_i+1).
\end{equation*}Therefore, a progressively first-failure censored sample at each stress level can also be considered as a progressively Type-II censored sample of size $n^*_i$ with censoring scheme $R^*_i=(R^*_{i,1},\dots,R^*_{i,m_i})$. Consequently, the theoretical results for progressive Type-II censoring can be applied directly to progressive first-failure censoring. Hence, from Eq. (\ref{likelihoodALT}), the log-likelihood function for $(\beta_0,\beta_1,\sigma)$ can be written as
\begin{equation*}
	\ln L = \mbox{constant} - \left(\sum^k_{i=1}m_i\right) \ln\sigma+\sum^k_{i=1}\sum^{m_i}_{j=1} \ln \phi(z_{i,j})+\sum^k_{i=1}\sum^{m_i}_{j=1}R^*_{i,j}\ln[1-\Phi(z_{i,j})],
\end{equation*}where
\begin{equation*}
	z_{i,j}=\frac{y_{i,j}-(\beta_0+\beta_1x_i)}{\sigma},\quad i=1,2,\dots,k;\quad j=1,2,\dots,m_i.
\end{equation*}Note that the MLEs of $\beta_0,\beta_1,$ and $\sigma$ exist only if $m_i>0$ for $i=1,2,\dots,k$ in Eq. (\ref{likelihoodALT}). Upon using the following expressions
\begin{eqnarray*}
	\frac{\partial z_{i,j}}{\partial \beta_0} &=& - \frac{1}{\sigma},\\
	\frac{\partial z_{i,j}}{\partial \beta_1} &=& -\frac{x_i}{\sigma},\\
	\frac{\partial z_{i,j}}{\partial \sigma}&=&-\frac{z_{i,j}}{\sigma},\\
	\frac{\partial \Phi(z_{i,j})}{\partial \beta_0} &=& - \frac{\phi (z_{i,j})}{\sigma},\\
	\frac{\partial \Phi(z_{i,j})}{\partial \beta_1} &=& - \frac{x_i \phi(z_{i,j})}{\sigma},\\
	\frac{\partial \Phi(z_{i,j})}{\partial \sigma} &=& - \frac{z_{i,j} \phi(z_{i,j})}{\sigma},
	\end{eqnarray*}for $i=1,2,\dots,k$ and $j=1,2,...,m_i$, the MLE $\hat \beta_0, \hat{\beta_1},$ and $\hat \sigma$ can be obtained by solving the following likelihood equations
\begin{eqnarray*}
	\frac{\partial \ln L}{\partial  \beta_0} &=& -\frac{1}{\sigma}\sum^k_{i=1}\sum^{m_i}_{j=1}
    \left[\frac{1}{\phi(z_{i,j})}\cdot \frac{d \phi(z_{i,j})}{dz_{i,j}}-R^*_{i,j}\frac{\phi(z_{i,j})}{1- \Phi(z_{i,j})}\right] = 0,\\
	\frac{\partial \ln L}{\partial  \beta_1} &=& -\frac{1}{\sigma}\sum^k_{i=1}x_i \left\{ \sum^{m_i}_{j=1} \left[\frac{1}{\phi(z_{i,j})}\cdot \frac{d \phi(z_{i,j})}{dz_{i,j}}-R^*_{i,j}\frac{\phi(z_{i,j})}{1- \Phi(z_{i,j})}=0 \right] \right\} = 0,\\
	\frac{\partial \ln L}{\partial \sigma} &=& -\frac{1}{\sigma} \sum_{i=1}^k \left\{ m_i+ \sum^{m_i}_{j=1} z_{i,j} \left[\frac{1}{\phi(z_{i,j})}\cdot \frac{d \phi(z_{i,j})}{dz_{i,j}}-R^*_{i,j}\frac{\phi(z_{i,j})}{1- \Phi(z_{i,j})}=0 \right] \right\}=0.
\end{eqnarray*}Since the above equations cannot be solved analytically, numerical methods or iterative procedures must be used to determine the MLEs of $\beta_0,\beta_1$,and $\sigma$. Denoting $\mathbf{\theta}=( \theta_1,\theta_2,\theta_3)'=(\beta_0,\beta_1,\sigma)'$,  under standard regularity conditions \citet{LinChien-Tai2011Apom}, for a large sample size $\sum_{i=1}^k n_i=N$, the vector of MLEs $\mathbf{ \hat \theta}$ is approximately distributed as multivariate normal with mean vector \textbf{$\theta$} and variance-covariance matrix $\mathit{I}^{-1}(\mathbf{\theta})$,
which is the inverse of the Fisher information matrix given by
\begin{equation}\label{FImatrix}
	\textit{I}(\mathbf{\theta})=-E \left\{\frac{\partial^2 ln L (\theta}{\partial\theta_i\partial\theta_j} \right\}=- \left[ \begin{matrix} I_{11}&I_{12}&I_{13}\\ I_{12}&I_{22}&I_{23}\\I_{13}&I_{23}&I_{33}\end{matrix}\right].
\end{equation}The expression of the elements of $\mathit{I}(\mathbf{\theta})$ in Eq. (\ref{FImatrix}) is detailed in the Appendix.

\section{Optimal ALT experiment}

This section introduces the sequential variable neighborhood search (seqVNS) algorithm. For the implementation, we used four commonly used optimization criteria, listed below.
\begin{description}
	\item[I.] D-optimality: Maximize the determinant of the Fisher incormation matrix, $\textit{I}(\mathbf{\theta})$.
	\item[II.] A-optimality: Minimize the trace of the inverse of the Fisher incormation matrix, $\textit{I}(\mathbf{\theta})$. 
	\item[III.] V-optimality: Minimize the prediction variance of the 100qth percentile of the underlying lifetime distribution at a specific stress level $x$, that is, 
\begin{center}
	$\mbox{Var}(\hat{\beta_0} + \hat{\beta_1}x + h\hat{\sigma})= \mbox{Var}(\hat{\beta_0}) + x^2 \mbox{Var}(\hat{\beta_1}) + h^2 \mbox{Var}(\hat{\sigma}) + 2x\mbox{Cov}(\hat{\beta_0},\hat{\beta_1})+ 2h \mbox{Cov}(\hat{\beta_0},\hat{\sigma}) + 2xh\mbox{Cov}(\hat{\beta_1},\hat{\sigma})$,
\end{center}where $h=\ln[-ln(1 - q)]$.
	
	\item[IV.] Minimize the variance of the estimator of $\beta$, that is, Var($\hat{\beta}_1)$.
\end{description}

As noted, a censoring mechanism in an ALT reduces cost and time; designing an optimal ALT means computing optimal values for the design parameters $n_i$, $m_i$, and $\mathbf{R}_i$, $i=1, 2,\cdots, k$, for given $N$, $M$, and stress levels $k$. In practice, $N$ and $M$ are known a priori, so the degree of censoring, defined as $$\alpha=1-\frac{M}{Nh}$$is controlled. We considered three group-allocation settings to begin the optimization process as follows.
\begin{description}
	\item[Settings 1:] By fixing the same degree of censoring at each stress level, which equals the overall degree of censoring, that is, $q_i = \alpha, i=1, 2,\cdots, k$, where $q_i = 1-m_i/n_i$, leading to determining the optimal allocations for $(n_1, n_2,\cdots, n_k)$ and $(\mathbf{R}_1, \mathbf{R}_2,\cdots, \mathbf{R}_k)$.
	\item[Settings 2:] By fixing the number of groups allocated to each stress level, that is, fixing $n_i$ for $i=1, 2,\cdots, k$, leading to determining the optimal allocations for $(m_1, m_2,\cdots, m_k)$ and $(\mathbf{R}_1, \mathbf{R}_2,\cdots, \mathbf{R}_k)$.
	\item[Settings 3:] By putting no specific constraint on either the number of groups allocated to each stress level or the degree of censoring at each stress level, that is, no restriction on $n_i$ and $q_i$ for $i=1, 2,\cdots, k$, leading to determining the optimal allocations for $(n_1, n_2,\cdots, n_k)$, $(m_1, m_2,\cdots, m_k)$ and $(\mathbf{R}_1, \mathbf{R}_2,\cdots, \mathbf{R}_k)$.
\end{description}Therefore, we propose the following procedure to determine the optimal experimental plan.

\begin{description}
	\item[Step 1:] For given values of $N$ and $k$, distribute the $N$ available groups evenly across each $k$ stress levels, by setting, $n_i = [N/k]$ for $i = 1, 2, \cdots, k - 1$ and $n_k = N - (k - 1)[N/k]$, where $[a]$  is the largest integer not greater than $a$.
	\item[Step 2:] For given $\alpha$ or $q_i=\alpha$, determine the values of $m_i$ based on the values of $n_i$ for $i = 1,\cdots, k$ in Step 1.
	\item[Step 3:] For the values of $n_i$ and $m_i$ computed in Steps 1 and 2, use the seqVNS algorithm
	to determine the optimal choices of $\mathbf{R}_i$, $i = 1, \ldots, k$, that optimize the corresponding objective function at each stress level. When applying the seqVNS algorithm, we used $(0, \cdots, 0, n_i-m_i)$ as the initial solution.
	\item[Step 4:] Letting $n_i$ and $m_i$ vary, repeat Step 3. Therefore, an optimal experimental design $(n_i^*, m_i^*,  \mathbf{R}^*_i), i=1, \cdots, k$,
	is the one that optimizes the objective function among all possible combinations of $n_i$, $m_i$, and  $\mathbf{R}_i$  for $i = 1, \cdots, k$.
\end{description}

\subsection{Sequential variable neighborhood search algorithm}

Variable neighborhood search is a well-known metaheuristic algorithm, proposed by \cite{Hensen_1999}, which systematically approaches the optimal solution through the interconnected (or nested) neighborhoods. At each step, the algorithm finds a new, improved local optimum in the neighborhood of the previous one and stops when it finds no further improvement. \cite{Ritwik_VNS} proposed a neighborhood structure and developed a VNS algorithm for computing optimal traditional life-testing experiments. Following the idea, this article proposes a sequential variable neighborhood search (seqVNS) for computing optimal accelerated life-testing experiments. The seqVNS applies the VNS algorithm sequentially at each stress level. For given $n_i$ and $m_i$, we define the set of all designs in the $i$th stress level
\begin{equation*}
	\mbox{CS}(n_i, m_i) = \bigg\{ \scriptstyle \mathbf{R}_i=(R_{i,1}, \dots,R_{i,m_i}) \in \mathcal{N}^{m_i} |   \sum_{j=1}^{m_i} R_{i,j} = n_i - m_i \mbox{~and~} \mathcal{N} = \{ 0, 1,\cdots, n_i-m_i \}      \bigg\},
\end{equation*}such that
\begin{equation*}
 \mbox{CS}(N, M) =	\bigcup_{i=1}^k \mbox{CS}(n_i, m_i).
\end{equation*}
Therefore, the $j$th neighborhood $N_j(\mathbf{R}^0_i)$ for any design $\mathbf{R}^0_i = (R^0_{i,1}, \dots,R^0_{i,m_i})$ in $\mbox{CS}(n_i, m_i)$ is defined as
\begin{equation*}
	N_j(\mathbf{R}^0_i) = \bigg\{ \mathbf{R}_i: \mathbf{R}_i\in \mbox{CS}(n_i, m_i) \mbox{~and~} || \mathbf{R}_i - \mathbf{R}^0_i ||< j+1 \bigg\},
\end{equation*}for $j=1, 2,\cdots,j_{\tiny{\mbox{max}}}$, where $j_{\tiny{\mbox{max}}} = \underset{i}{\mbox{max}}~ R^0_{i,m_i}$, and $||\cdot||$ denotes the standard Euclidean norm. Based on the above neighborhood structures in the $k$ stress levels, the pseudo code of the seqVNS algorithm is described as follows:
\vspace{2mm}
\noindent\rule{13.6cm}{1pt}
\begin{description}
	\item[\textit{Group-allocation.}] For given $N$, $k$ and $\alpha$, choose any one of the Settings 1, 2 or 3. Determine $n_i$ and $m_i$, for $i=1, 2,\cdots,k,$ using Steps 1 and 2. For stress level $i$, set $\mathbf{R}_{i^{'}} = \mathbf{0}, i^{'} \neq i$ in Step 3.
	\item[\textit{Initialization.}] Choose an initial design $\mathbf{R}^0_i \in \mbox{CS}(n_i, m_i)$ and stopping condition $j_{\tiny{\mbox{max}}} = \underset{i}{\mbox{max}}~ R^0_{i,m_i}$ for $\mathbf{R}^0_i = (R^0_{i,1}, \dots,R^0_{i,m_i})$. Identify the sequence of nested neighborhoods $N_j(\mathbf{R}^0_i)$ for $j = 1, 2,\cdots,j_{\tiny{\mbox{max}}} $, that will be used in the search.
	
	\item[\textit{Repeat.}] Set $j\leftarrow 1$;  until $j=j_{\scriptsize{\mbox{max}}}$, repeat the following steps:
	\begin{description}
		\item[(a) \textit{Local search.}] Apply the local search method with $\mathbf{R}^0_i$ as the initial design; denote the resulting local optimum as $\mathbf{R}^{\tiny{\mbox{opt}_j}}_i$ in $N_j(\mathbf{R}^0_i)$.
	
		\item[(b) \textit{Move or not.}] Choose the next step accordingly:
		\begin{description}
			\item[1.]  If $ \mathbf{R}^0_i \neq \mathbf{R}^{\tiny{\mbox{opt}_j}}_i$, set $\mathbf{R}^0_i\leftarrow \mathbf{R}^{\tiny{\mbox{opt}_j}}_i$, and repeat \textit{local search}.
			
			\item[2.] If $ \mathbf{R}^0_i = \mathbf{R}^{\tiny{\mbox{opt}_j}}_i$, set $j\leftarrow j + 1$ and repeat \textit{local search}.
		\end{description}
	\end{description}
	\item[\textit{Output.}] After completing Step 3, $\mathbf{R}_i$ for $ i = 1, 2,\cdots, k,$ are obtained; Step 4 then provides the final optimal design.
\end{description}
\noindent\rule{13.6cm}{1pt}
\vspace{2mm}

In the numerical illustration section, we have found that the seqVNS achieves the optimal design when $N$ is small. However, for large $N$, it is difficult to verify this. In such cases, although we shall refer to this as the optimal solution, we mean the solution to be near-optimal.

\section{Numerical illustration}

In this section, we present the optimal sample allocation and corresponding optimal design for the Weibull log-location-scale regression model under Settings 1, 2, and 3. The Appendix provides expressions for the Fisher information matrix under the Weibull model. We considered four different optimality criteria I, II, III, and IV under scenarios with $k=2, 3,$ and 4, stress levels, the number of groups $N = 20, 30, 40,$ and 50, and censoring proportions $\alpha = 0.55,$ and 0.75. We chose high censoring levels to keep the cardinality of the set of feasible designs $\mbox{CS}(N, M)$ large.  We assume a group size of $h=2$ in all cases. The notation $a_{(b)}$ represents $a$ repeated $b$ times; that is, $0_{(4)}$ represents (0, 0, 0, 0).

To evaluate seqVNS performance, we compare the optimal designs obtained through the complete search method (CSM) and seqVNS. In all cases, seqVNS yields the same optimal designs as CSM within the feasible design set $\mbox{CS}(N, M)$. We also report the CPU time (in seconds) spent in computation for both approaches. All the computations are carried out using an Intel(R) Core(TM) i3-8130 U processor CPU \@2.20 GHz. Our numerical studies show that the seqVNS computes the optimal design in significantly less time than that of CSM, and we quantify the percentage of gain in computation time by 
\begin{equation*}
	\mbox{\% Gain}= \frac{\mbox{CPU time in CSM} - \mbox{CPU time in seqVNS}}{\mbox{CPU time in CSM}}.
\end{equation*}Although in most of the cases, $\% \mbox{Gain}$ is high and positive, in a few cases (specially when $n_i$ and $m_i$ are small) it is negative when the CPU time in CSM is marginally higher than in seqVNS. 

Tables 1-14 provide evidence of the effectiveness of seqVNS in identifying optimal designs while substantially reducing computational time as compared to the complete search method. The purpose of this demonstration is to observe how the number of groups, stress levels, and the experimental setting influence the allocation of experimental units, the censoring schemes, and the precision of the parameter and quantile estimators. Under the Weibull regression model with a censoring proportion of $\alpha=0.75 $ for Setting 1, concentrating experimental units at a particular stress level can provide substantial information about the model parameters. In particular, for D-optimality, the allocation is concentrated at the extreme stress level in several cases. Setting 2, on the other hand, favors a more balanced allocation, particularly when the number of stress levels is not even. Such allocations allow the experimental design to collect information from several stress levels rather than relying predominantly on a single one. For Setting 3, the results indicate that the optimal allocation depends strongly on the experimental setting and the optimization criterion. This setting becomes particularly attractive in terms of D-optimality when the number of stress levels increases. Setting 3 is also effective for A-optimality and quantile-based criteria when the number of stress levels is greater than 2. For k=2, Settings 1 and 2 perform better for both A- and D-optimality criteria.

The most important finding across the tables is the substantial reduction in computational time (CPU time) achieved by seqVNS compared to CSM, while the proposed seqVNS achieves the same designs as CSM. This is particularly interesting for Setting 3, where the optimization problem becomes considerably more demanding compared to Settings 1 and 2. For Setting 1, the optimal designs exhibit a highly concentrated structure. Setting 2 favors a more balanced distribution, while Setting 3 combines a relatively balanced allocation. In all cases, \%Gain is considerably high, indicating the usefulness of the proposed algorithm. In particular, because the optimization problem is NP-hard, the proposed seqVNS is a good alternative when the CSM is ineffective. For large values of $N$ and $\alpha$, we apply seqVNS with numerous initial designs, and the results in Tables 15 and 16 show that seqVNS attains the same optimal design. This clearly shows the evidence that the optimum design obtained through the proposed seqVNS algorithm is robust with respect to the initial input. Although we refer to it as the optimal design, we mean it is a near-optimal design, as the true optimal design is difficult to verify through CSM. 

\section{Conclusion and future direction}

This article presents a metaheuristic-based seqVNS algorithm that yields optimal or near-optimal designs more quickly (CPU time) than CMS. The robustness of the optimal design with respect to the initial design as input is established. In a real-world scenario, when designing an ALT under progressive first-failure censoring, the proposed seqVNS is a practical approach, especially when the number of groups and the desired degree of censoring are moderate to high. This is particularly effective when a CSM fails to provide an optimal design. 

This article also opens up a few interesting directions for further research. First, when the seqVNS provides a reasonably effective optimal design, there is scope for further development and modification of it. For instance, the seqVNS searches for an optimal design sequentially at each stress level. However, developing an algorithm that searches for an optimal design simultaneously across all stress levels would be an interesting research problem. Further reduction in computational time (CPU time) may be achievable in that approach. Second, different types of progressive censoring (joint progressive, block progressive, etc.) have their own complexity, leading to difficult optimal design problems, particularly for NP-hard designs; a new or modified seqVNS is necessary. Our present research is going in these two directions, and we hope to report our findings in future research articles.

\section*{Appendix}

A1. The second derivatives of the log-likelihood function
\begin{align*}
	\frac{\partial^2 \ln L}{\partial \beta_0^2}
	&= -\frac{1}{\sigma^2}
	\sum_{i=1}^k \sum_{j=1}^{m_i}
	\Bigg\{
	\frac{1}{\phi(z_{i,j})}
	\Bigg[
	\frac{1}{\phi(z_{i,j})}
	\left(\frac{d\phi(z_{i,j})}{dz} \right)^2
	-
	\frac{d^2\phi(z_{i,j})}{dz^2}
	\Bigg]
	\nonumber\\
	&\qquad
	+\frac{R^*_{i,j}}{1-\Phi(z_{i,j})}
	\Bigg[
	\frac{d\phi(z_{i,j})}{dz}
	+\frac{\phi^2(z_{i,j})}{1-\Phi(z_{i,j})}
	\Bigg]
	\Bigg\},
	\\[10pt]
	\frac{\partial^2 \ln L}{\partial \beta_0\partial \beta_1}
	&= -\frac{1}{\sigma^2}
	\sum_{i=1}^k \sum_{j=1}^{m_i} x_i
	\Bigg\{
	\frac{1}{\phi(z_{i,j})}
	\Bigg[
	\frac{1}{\phi(z_{i,j})}
	\left(\frac{d\phi(z_{i,j})}{dz} \right)^2
	-
	\frac{d^2\phi(z_{i,j})}{dz^2}
	\Bigg]
	\nonumber\\
	&\qquad
	+\frac{R^*_{i,j}}{1-\Phi(z_{i,j})}
	\Bigg[
	\frac{d\phi(z_{i,j})}{dz}
	+\frac{\phi^2(z_{i,j})}{1-\Phi(z_{i,j})}
	\Bigg]
	\Bigg\},
	\\[10pt]
	\frac{\partial^2 \ln L}{\partial \beta_0\partial \sigma}
	&= -\frac{1}{\sigma}
	\left(\frac{\partial \ln L}{\partial \beta_0}\right)
	-\frac{1}{\sigma^2}
	\sum_{i=1}^k \sum_{j=1}^{m_i} z_{i,j}
	\Bigg\{
	\frac{1}{\phi(z_{i,j})}
	\Bigg[
	\frac{1}{\phi(z_{i,j})}
	\left(\frac{d\phi(z_{i,j})}{dz}\right)^2
	-
	\frac{d^2\phi(z_{i,j})}{dz^2}
	\Bigg]
	\nonumber\\
	&\qquad
	+\frac{R^*_{i,j}}{1-\Phi(z_{i,j})}
	\Bigg[
	\frac{d\phi(z_{i,j})}{dz}
	+\frac{\phi^2(z_{i,j})}{1-\Phi(z_{i,j})}
	\Bigg]
	\Bigg\},
	\\[10pt]
	\frac{\partial^2 \ln L}{\partial \beta_1^2}
	&= -\frac{1}{\sigma^2}
	\sum_{i=1}^k \sum_{j=1}^{m_i} x_i^2
	\Bigg\{
	\frac{1}{\phi(z_{i,j})}
	\Bigg[
	\frac{1}{\phi(z_{i,j})}
	\left(\frac{d\phi(z_{i,j})}{dz}\right)^2
	-
	\frac{d^2\phi(z_{i,j})}{dz^2}
	\Bigg]
	\nonumber\\
	&\qquad
	+\frac{R^*_{i,j}}{1-\Phi(z_{i,j})}
	\Bigg[
	\frac{d\phi(z_{i,j})}{dz}
	+\frac{\phi^2(z_{i,j})}{1-\Phi(z_{i,j})}
	\Bigg]
	\Bigg\},
	\\[10pt]
	\frac{\partial^2 \ln L}{\partial \beta_1\partial \sigma}
	&= -\frac{1}{\sigma}
	\left(\frac{\partial \ln L}{\partial \beta_1}\right)
	-\frac{1}{\sigma^2}
	\sum_{i=1}^k \sum_{j=1}^{m_i} x_i z_{i,j}
	\Bigg\{
	\frac{1}{\phi(z_{i,j})}
	\Bigg[
	\frac{1}{\phi(z_{i,j})}
	\left(\frac{d\phi(z_{i,j})}{dz}\right)^2
	-
	\frac{d^2\phi(z_{i,j})}{dz^2}
	\Bigg]
	\nonumber\\
	&\qquad
	+\frac{R^*_{i,j}}{1-\Phi(z_{i,j})}
	\Bigg[
	\frac{d\phi(z_{i,j})}{dz}
	+\frac{\phi^2(z_{i,j})}{1-\Phi(z_{i,j})}
	\Bigg]
	\Bigg\},
	\\[10pt]
	\frac{\partial^2 \ln L}{\partial \sigma^2}
	&= -\frac{1}{\sigma}
	\left(\frac{\partial \ln L}{\partial \sigma}\right)
	-\frac{1}{\sigma^2}
	\sum_{i=1}^k \sum_{j=1}^{m_i} z_{i,j}
	\Bigg\{
	\frac{z_{i,j}}{\phi(z_{i,j})}
	\Bigg[
	\frac{1}{\phi(z_{i,j})}
	\left(\frac{d\phi(z_{i,j})}{dz}\right)^2
	-
	\frac{d^2\phi(z_{i,j})}{dz^2}
	\Bigg]
	\nonumber\\
	&\qquad
	-\frac{1}{\phi(z_{i,j})}
	\frac{d\phi(z_{i,j})}{dz}
	+\frac{R^*_{i,j}\phi(z_{i,j})}
	{1-\Phi(z_{i,j})}
	\nonumber\\
	&\qquad
	+\frac{z_{i,j}R^*_{i,j}}
	{1-\Phi(z_{i,j})}
	\Bigg[
	\frac{d\phi(z_{i,j})}{dz}
	+\frac{\phi^2(z_{i,j})}{1-\Phi(z_{i,j})}
	\Bigg]
	\Bigg\}.
\end{align*}The main expressions in the elements of $I(\theta)$ of (4) can be simplified with: $\phi(z)=exp(z-e^z)$ and $\Phi(z)=1-exp(-e^z)$ being the standard PDF and CDF of the extreme value distribution, as follows:

\begin{eqnarray*}
	\frac{\phi(z)}{1-\Phi(z)} &=& e^z,\\
	\frac{1}{\phi(z)} \Sb{\frac{1}{\phi(z)}\Pb{\frac{d\phi(z)}{dz}}^2 - \frac{d^2\phi(z)}{dz^2}} &=& e^z,\\
	\frac{1}{\phi(z)}\cdot\frac{d\phi(z)}{dz} &=& 1-e^z,\\
	\frac{d\phi(z)}{dz}+\frac{\phi^2(z)}{1-\Phi(z)} &=& \phi(z);
\end{eqnarray*}

B. The expected Fisher information matrix
For $i=1,\dots,k$, the PDF of the $j_th$ $(1 \leq j \leq m_i)$ progressively first failure censored order statistic at stress level $x_i$ is given by (see Kamps and Cramer, 2001)
\[ f_{i,j}(z_{i,j})=c_{j-1}\sum^j_{l=1}a_{l,j}f_i(z_{i,j})(1-F_i(z_{i,j}))^{\gamma_l-1}, -\infty<z_{i,j}<\infty,\]where
\begin{eqnarray*}
	c_{j-1} &=& \prod^j_{l=1}\gamma_l\ for\ 1 \leq j \leq m_i\\
	\gamma_l &=& m_i - l +1+\sum^{m_i}_{s=l}R^*_{i,s} \ for \ 1 \leq j \leq m_i\\
	(here \ R^*_{i,s} &=& h(R_{i,s}+1)-1),\\
	a_{l,j} &=& \prod^j_{s=1, s\neq l}\frac{1}{\gamma_s - \gamma_{l}},  for \ 1 \leq l \leq j \leq m_i.\\
\end{eqnarray*}Extreme value model\\
Therefore, the elements of $I(\theta)$ of (4) are as follows:
\begin{eqnarray*}
	I_{1,1} &=& - \frac{1}{\sigma^2} \sum_{i=1}^k \sum_{j=1}^{m_i}(R^*_{i,j} + 1) E[\exp(Z_{i,j)}],\\
	I_{1,2} &=& - \frac{1}{\sigma^2} \sum_{i=1}^k \sum_{j=1}^{m_i}x_i(R^*_{i,j} + 1) E[\exp(Z_{i,j)}],\\
	I_{1,3} &=& - \frac{1}{\sigma^2} \sum_{i=1}^k \sum_{j=1}^{m_i}(R^*_{i,j} + 1) E[Z_{i,j}\exp(Z_{i,j)}],\\
	I_{2,2} &=& - \frac{1}{\sigma^2} \sum_{i=1}^k \sum_{j=1}^{m_i}x^2_i(R^*_{i,j} + 1) E[\exp(Z_{i,j)}],\\
	I_{2,3} &=& - \frac{1}{\sigma^2} \sum_{i=1}^k \sum_{j=1}^{m_i}x_i(R^*_{i,j} + 1) E[Z_{i,j}\exp(Z_{i,j)}],\\
	I_{3,3} &=& - \frac{1}{\sigma^2} \sum_{i=1}^k \sum_{j=1}^{m_i}\left\{(R^*_{i,j} + 1) (E[Z^2_{i,j}\exp(Z_{i,j)}] +E[Z_{i,j} \exp(Z_{i,j})])-E(Z_{i,j})\right\}, \\
\end{eqnarray*}where
\[E[Z^{\kappa}_{i,j} \exp(qZ_{i,j})] = c_{j-1} \sum^j_{l=1} a_{l,j} \Pb{\frac{1}{\gamma^{q+1}_l}}\int_0^\infty t^q(\ln t - \ln \gamma_l)^{\kappa} e^{-t}dt,\]
and
\[ \int_0^\infty t^q(\ln t - \ln \gamma_l)^{\kappa} e^{-t}dt\]

\[= \begin{cases} \Gamma(q+1) & \text{if $\kappa=0$,}\\ \Gamma'(q+1) - \ln \gamma_l \Gamma(q+1) & \text{if $\kappa=1$},\\ \Gamma''(q+1) - 2\ln \gamma_l \Gamma'(q+1)+(\ln \gamma_l)^2 \Gamma(q+1) & \text{if $\kappa=2$.}
\end{cases} \]In particular, when q=0 and $\kappa=1$;
\[\int_0^\infty t^q(\ln t - \ln \gamma_l)^{\kappa}e^{-t}dt=- \gamma-\ln \gamma_l,\]and when q=1,
\[ \int_0^\infty t^q(\ln t - \ln \gamma_l)^{\kappa} e^{-t}dt\]
\[= \begin{cases} 1 & \text{if $\kappa=0$,}\\ 1 - \gamma - \ln \gamma_l  & \text{if $\kappa=1$},\\ \gamma^2 - 2 \gamma + \frac{\pi^2}{6} - 2(1-\gamma)\ln\gamma_l+ (\ln \gamma_l)^2  & \text{if $\kappa=2$.}
\end{cases} \]
where $\gamma \approx 0.577215665$ is the Euler-Mascheroni constant.

\bibliographystyle{apalike}
\bibliography{reference}

\begin{sidewaystable}
\centering
\tiny
\caption{ Optimal allocations and designs for the Weibull distribution when $N$ = 20, $h=2$, $k=2$, $X=(-0.5,0.5)$, and $\alpha=0.75$}

\begin{tabular}{llllllllllllllllll}\hline 
& \multirow{2}{*}{Method} & \multirow{2}{*}{$n_1$} & \multirow{2}{*}{$n_2$} & \multirow{2}{*}{$m_1$} & \multirow{2}{*}{$m_2$} & \multirow{2}{*}{$R_1$} & \multirow{2}{*}{$R_2$} & \multirow{2}{*}{D-optimal} & \multirow{2}{*}{Var($\hat{\beta}_0$)} & \multirow{2}{*}{Var($\hat{\beta}_1$)} & \multirow{2}{*}{Var($\hat{\sigma}$)} & \multirow{2}{*}{A-optimal} & \multicolumn{3}{c}{V-optimal} &   CPU &  \multirow{2}{*}{\%Gain} \\\cline{14-16}
        &        &       &       &       &       &       &       &          &                      &                      &                     &              &     Var($\hat{t}_{0.05}$)                 &    Var($\hat{t}_{0.5}$)              &      Var($\hat{t}_{0.95}$)                & Time &      \\\hline
\parbox[t]{2mm}{\multirow{12}{*}{\rotatebox[origin=c]{90}{Settings 1}}} & CSM & 5 & 15 & 5 & 5 & ($0_{(5)}$) & ($10,0_{(4)}$) & $\mathbf{1344.80}$ & 0.1010 & 0.4028 & 0.0186 & 0.5224 & 0.7820 & 0.4146 & 0.4294 & 0.54 & \\
 & seqVNS & 5 & 15 & 5 & 5 & ($0_{(5)}$) & ($10,0_{(4)}$) & $\mathbf{1344.80}$ & 0.1010 & 0.4028 & 0.0186 & 0.5224 & 0.7820 & 0.4146 & 0.4294 & 0.07 & 86.63\% \\
 & CSM & 10 & 10 & 5 & 5 & ($5,0_{(4)}$) & ($5,0_{(4)}$) & 1262.09 & 0.1006 & $\mathbf{0.4000}$ & 0.0198 & 0.5204 & 0.7899 & 0.4113 & 0.4343 & 0.28 & \\
 & seqVNS & 10 & 10 & 5 & 5 & ($5,0_{(4)}$) & ($5,0_{(4)}$) & 1262.09 & 0.1006 & $\mathbf{0.4000}$ & 0.0198 & 0.5204 & 0.7899 & 0.4113 & 0.4343 & 0.03 & 91.06\% \\
 & CSM & 10 & 10 & 5 & 5 & ($5,0_{(4)}$) & ($5,0_{(4)}$) & 1262.09 & 0.1006 & 0.4000 & 0.0198 & $\mathbf{0.5204}$ & 0.7899 & 0.4113 & 0.4343 & 0.28 & \\
 & seqVNS & 10 & 10 & 5 & 5 & ($5,0_{(4)}$) & ($5,0_{(4)}$) & 1262.09 & 0.1006 & 0.4000 & 0.0198 & $\mathbf{0.5204}$ & 0.7899 & 0.4113 & 0.4343 & 0.03 & 91.18\%\\
\hline 
\end{tabular}
\end{sidewaystable}

\begin{sidewaystable}
\centering
\tiny
\caption{ Optimal allocations and designs for the Weibull distribution when $N$ = 30, $h=2$, $k=2$, $X=(-0.5,0.5)$, and $\alpha=0.75$}
\begin{tabular}{llllllllllllllllll}
\hline
                                                         
 & \multirow{2}{*}{Method} & \multirow{2}{*}{$n_1$} & \multirow{2}{*}{$n_2$} & \multirow{2}{*}{$m_1$} & \multirow{2}{*}{$m_2$} & \multirow{2}{*}{$R_1$} & \multirow{2}{*}{$R_2$} & \multirow{2}{*}{D-optimal} & \multirow{2}{*}{Var($\hat{\beta}_0$)} & \multirow{2}{*}{Var($\hat{\beta}_1$)} & \multirow{2}{*}{Var($\hat{\sigma}$)} & \multirow{2}{*}{T-optimal} & \multicolumn{3}{c}{V-optimal} & CPU  & \multirow{2}{*}{\% Gain} \\\cline{14-16}
 
  &  &  &  &  &  &  &  &  &  &  &  &  &  Var($\hat{t}_{0.05}$) & Var($\hat{t}_{0.5}$) & Var($\hat{t}_{0.95}$)  & Time  &  \\\hline

\parbox[t]{2mm}{\multirow{24}{*}{\rotatebox[origin=c]{90}{Settings 1}}} & CSM & 7 & 23 & 7 & 8 & ($0_{(7)}$) & ($15,0_{(7)}$) & $\mathbf{4843.81}$ & 0.0679 & 0.2687 & 0.0116 & 0.3482 & 0.5139 & 0.2782 & 0.2834 & 4.14 &\\
& seqVNS & 7 & 23 & 7 & 8 & ($0_{(7)}$) & ($15,0_{(7)}$) & $\mathbf{4843.81}$ & 0.0679 & 0.2687 & 0.0116 & 0.3482 & 0.5139 & 0.2782 & 0.2834 & 0.25 & 94.04\% \\
   & CSM & 14 & 16 & 7 & 8 & ($1_{(7)}$) & ($1_{(8)}$) & 2448.85 & 0.0686 & $\mathbf{0.2679}$ & 0.0229 & 0.3594 & 0.6012 & 0.2683 & 0.3534 & 4.07 & \\
   & seqVNS & 13 & 17 & 7 & 8 & ($6,0_{(6)}$) & ($9,0_{(7)}$) & 4562.50 & 0.0676 & $\mathbf{0.2679}$ & 0.0123 & 0.3478 & 0.5195 & 0.2766 & 0.2863 & 0.23 & 94.38\% \\
   & CSM & 12 & 18 & 7 & 8 & ($5,0_{(6)}$) & ($10,0_{(7)}$) & 4582.92 & 0.0676 & 0.2679 & 0.0122 & $\mathbf{0.3478}$ & 0.5191 & 0.2767 & 0.2860 & 4.32 &\\
   & seqVNS & 12 & 18 & 7 & 8 & ($5,0_{(6)}$) & ($10,0_{(7)}$) & 4582.92 & 0.0676 & 0.2679 & 0.0122 & $\mathbf{0.3478}$ & 0.5191 & 0.2767 & 0.2860 & 0.23 & 94.76\%\\
\hline 
\end{tabular}
\end{sidewaystable}

\begin{sidewaystable}
\centering
\tiny
\caption{(Continued)}
\begin{tabular}{llllllllllllllllll}
\hline

 & \multirow{2}{*}{Method} & \multirow{2}{*}{$n_1$} & \multirow{2}{*}{$n_2$} & \multirow{2}{*}{$m_1$} & \multirow{2}{*}{$m_2$} & \multirow{2}{*}{$R_1$} & \multirow{2}{*}{$R_2$} & \multirow{2}{*}{D-optimal} & \multirow{2}{*}{Var($\hat{\beta}_0$)} & \multirow{2}{*}{Var($\hat{\beta}_1$)} & \multirow{2}{*}{Var($\hat{\sigma}$)} & \multirow{2}{*}{T-optimal} & \multicolumn{3}{c}{V-optimal} & CPU  & \multirow{2}{*}{\% Gain} \\\cline{14-16}
 
  &  &  &  &  &  &  &  &  &  &  &  &  &  Var($\hat{t}_{0.05}$) & Var($\hat{t}_{0.5}$) & Var($\hat{t}_{0.95}$)  & Time  &  \\\hline
  
\parbox[t]{2mm}{\multirow{36}{*}{\rotatebox[origin=c]{90}{Settings 2}}} & CMS & 15 & 15 & 7 & 8 & ($8,0_{(6)}$) & ($7,0_{(7)}$) & $\mathbf{4549.39}$ & 0.0676 & 0.2679 & 0.0123 & 0.3478 & 0.5196 & 0.2766 & 0.2865 & 2.95 & \\
   & seqVNS & 15 & 15 & 7 & 8 & ($8,0_{(6)}$) & ($7,0_{(7)}$) & $\mathbf{4549.39}$ & 0.0676 & 0.2679 & 0.0123 & 0.3478 & 0.5196 & 0.2766 & 0.2865 & 0.35 & 88.00\% \\
 & CMS & 15 & 15 & 8 & 7 & ($5,2,0_{(6)}$) & ($8,0_{(6)}$) & 4419.81 & 0.0675 & $\mathbf{0.2679}$ & 0.0127 & 0.3480 & 0.5229 & 0.2761 & 0.2882 & 2.84 &\\
   & seqVNS & 15 & 15 & 8 & 7 & ($7,0_{(7)}$) & ($8,0_{(6)}$) & 4549.39 & 0.0676 & $\mathbf{0.2679}$ & 0.0123 & 0.3478 & 0.5196 & 0.2766 & 0.2865 & 0.21 & 92.62\%\\
   & CMS & 15 & 15 & 8 & 7 & ($7,0_{(7)}$) & ($8,0_{(6)}$) & 4549.39 & 0.0676 & 0.2679 & 0.0123 & $\mathbf{0.3478}$ & 0.5196 & 0.2766 & 0.2865 & 2.62 & \\
   & seqVNS & 15 & 15 & 8 & 7 & ($7,0_{(7)}$) & ($8,0_{(6)}$) & 4549.39 & 0.0676 & 0.2679 & 0.0123 & $\mathbf{0.3478}$ & 0.5196 & 0.2766 & 0.2865 & 0.21 & 91.98\% \\
\hline 
\end{tabular}
\end{sidewaystable}

\begin{sidewaystable}
\centering
\tiny
\caption{(Continued)}
\begin{tabular}{llllllllllllllllll}
\hline

 & \multirow{2}{*}{Method} & \multirow{2}{*}{$n_1$} & \multirow{2}{*}{$n_2$} & \multirow{2}{*}{$m_1$} & \multirow{2}{*}{$m_2$} & \multirow{2}{*}{$R_1$} & \multirow{2}{*}{$R_2$} & \multirow{2}{*}{D-optimal} & \multirow{2}{*}{Var($\hat{\beta}_0$)} & \multirow{2}{*}{Var($\hat{\beta}_1$)} & \multirow{2}{*}{Var($\hat{\sigma}$)} & \multirow{2}{*}{A-optimal} & \multicolumn{3}{c}{V-optimal} & CPU  & \multirow{2}{*}{\% Gain} \\\cline{14-16}
 
  &  &  &  &  &  &  &  &  &  &  &  &  &  Var($\hat{t}_{0.05}$) & Var($\hat{t}_{0.5}$) & Var($\hat{t}_{0.95}$)  & Time  &  \\\hline
  
\parbox[t]{2mm}{\multirow{12}{*}{\rotatebox[origin=c]{90}{Settings 3}}} & CSM & 13 & 17 & 8 & 7 & ($5,0_{(7)}$) & ($9,0_{(6)}$) & $\mathbf{5089.27}$ & 0.0633 & 0.2501 & 0.0126 & 0.3260 & 0.5119 & 0.2598 & 0.2678 & 224.18 & \\
   & seqVNS & 13 & 17 & 8 & 7 & ($5,0_{(7)}$) & ($9,0_{(7)}$) & $\mathbf{5089.27}$ & 0.0633 & 0.2501 & 0.0126 & 0.3260 & 0.5119 & 0.2598 & 0.2678 & 0.23 & 99.90\% \\
   & CSM & 15 & 15 & 8 & 7 & ($1_{(7)},0$) & ($1_{(7)}$) & 3095.19 & 0.0629 & $\mathbf{0.2500}$ & 0.0207 & 0.3336 & 0.5813 & 0.2521 & 0.3133 & 224.56& \\
   & seqVNS & 15 & 15 & 8 & 7 & ($7,0_{(7)}$) & ($7,0_{(6}$) & 5068.02 & 0.0633 & $\mathbf{0.2500}$ & 0.0126 & 0.3259 & 0.5125 & 0.2597 & 0.2680 & 0.25 & 99.89\% \\
   & CSM & 15 & 15 & 8 & 7 & ($7,0_{(7)}$) & ($7,0_{(6)}$) & 5068.02 & 0.0633 & 0.2500 & 0.0126 & $\mathbf{0.3259}$ & 0.5125 & 0.2597 & 0.2680 & 247.90 & \\
   & seqVNS & 15 & 15 & 8 & 7 & ($7,0_{(7)}$) & ($7,0_{(6)}$) & 5068.02 & 0.0633 & 0.2500 & 0.0126 & $\mathbf{0.3259}$ & 0.5125 & 0.2597 & 0.2680 & 0.25 & 99.90\% \\
\hline 
\end{tabular}
\end{sidewaystable}

\begin{sidewaystable}
\centering
\tiny

\caption{ Optimal allocations and designs for the Weibull distribution when $N$ = 40, $h=2$, $k=2$, $X=(-0.5,0.5)$, and $\alpha=0.75$}
\begin{tabular}{llllllllllllllllll}
\hline
                                                        
 & \multirow{2}{*}{Method} & \multirow{2}{*}{$n_1$} & \multirow{2}{*}{$n_2$} & \multirow{2}{*}{$m_1$} & \multirow{2}{*}{$m_2$} & \multirow{2}{*}{$R_1$} & \multirow{2}{*}{$R_2$} & \multirow{2}{*}{D-optimal} & \multirow{2}{*}{Var($\hat{\beta}_0$)} & \multirow{2}{*}{Var($\hat{\beta}_1$)} & \multirow{2}{*}{Var($\hat{\sigma}$)} & \multirow{2}{*}{T-optimal} & \multicolumn{3}{c}{V-optimal} & CPU  & \multirow{2}{*}{\% Gain} \\\cline{14-16}
 
  &  &  &  &  &  &  &  &  &  &  &  &  &  Var($\hat{t}_{0.05}$) & Var($\hat{t}_{0.5}$) & Var($\hat{t}_{0.95}$)  & Time  &  \\\hline

\parbox[t]{2mm}{\multirow{24}{*}{\rotatebox[origin=c]{90}{Settings 1}}} & CSM & 10 & 30 & 10 & 10 & ($0_{(10)}$) & ($20,0_{(9)}$) & $\mathbf{11989.48}$ & 0.0508 & 0.2005 & 0.0083 & 0.2596 & 0.3792 & 0.2078 & 0.2107 & 40.94 & \\
 & seqVNS & 10 & 30 & 10 & 10 & ($0_{(10)}$) & ($20,0_{(9)}$) & $\mathbf{11989.48}$ & 0.0508 & 0.2005 & 0.0083 & 0.2596 & 0.3792 & 0.2078 & 0.2107 & 0.67 & 98.35\% \\
 & CSM & 20 & 20 & 10 & 10 & ($8,1_{(2)},0_{(7)}$) & ($8,1_{(2)},0_{(7)}$) & 10727.13 & 0.0504 & $\mathbf{0.2000}$ & 0.0093 & 0.2597 & 0.3888 & 0.2062 & 0.2146 & 40.30& \\
 & seqVNS & 20 & 20 & 10 & 10 & ($10,0_{(9)}$) & ($10,0_{(9)}$) & 11330.72 & 0.0506 & $\mathbf{0.2000}$ & 0.0088 & 0.2594 & 0.3848 & 0.2070 & 0.2122 & 0.62& 98.45\%\\
 & CSM & 20 & 20 & 10 & 10 & ($10,0_{(9)}$) & ($10,0_{(9)}$) & 11330.72 & 0.0506 & 0.2000 & 0.0088 & $\mathbf{0.2594}$ & 0.3848 & 0.2070 & 0.2122 & 40.23 &\\
 & seqVNS & 20 & 20 & 10 & 10 & ($10,0_{(9)}$) & ($10,0_{(9)}$) & 11330.72 & 0.0506 & 0.2000 & 0.0088 & $\mathbf{0.2594}$ & 0.3848 & 0.2070 & 0.2122 & 0.62& 98.45\% \\
\hline
\end{tabular}
\end{sidewaystable}

\begin{sidewaystable}
\centering
\tiny
\caption{ Optimal allocations and designs for the Weibull distribution when $N$ = 50, $h=2$, $k=2$, $X=(-0.5,0.5)$, and $\alpha=0.75$}
\resizebox{\textheight}{!}{%
\begin{tabular}{llllllllllllllllll}
\hline
                                                      
 & \multirow{2}{*}{Method} & \multirow{2}{*}{$n_1$} & \multirow{2}{*}{$n_2$} & \multirow{2}{*}{$m_1$} & \multirow{2}{*}{$m_2$} & \multirow{2}{*}{$R_1$} & \multirow{2}{*}{$R_2$} & \multirow{2}{*}{D-optimal} & \multirow{2}{*}{Var($\hat{\beta}_0$)} & \multirow{2}{*}{Var($\hat{\beta}_1$)} & \multirow{2}{*}{Var($\hat{\sigma}$)} & \multirow{2}{*}{A-optimal} & \multicolumn{3}{c}{V-optimal} & CPU  & \multirow{2}{*}{\% Gain} \\\cline{14-16}
 
  &  &  &  &  &  &  &  &  &  &  &  &  &  Var($\hat{t}_{0.05}$) & Var($\hat{t}_{0.5}$) & Var($\hat{t}_{0.95}$)  & Time  &  \\\hline

\parbox[t]{2mm}{\multirow{12}{*}{\rotatebox[origin=c]{90}{Settings 1}}} & CSM & 45 & 5 & 13 & 12 & ($32,0_{(12)}$) & ($0_{(12)}$) & $\mathbf{29851.62}$ & 0.0406 & 0.1605 & 0.0052 & 0.2063 & 0.2733 & 0.1652 & 0.1667 & 432.79& \\
 & seqVNS & 45 & 5 & 13 & 12 & ($32,0_{(12)}$) & ($0_{(12)}$) & $\mathbf{29851.62}$ & 0.0406 & 0.1605 & 0.0052 & 0.2063 & 0.2733 & 0.1652 & 0.1667 & 2.59 &99.40\%\\
 & CSM & 26 & 24 & 13 & 12 & ($1_{(13)}$) & ($1_{(12)}$) & 11369.66 & 0.0411 & $\mathbf{0.1603}$ & 0.0137 & 0.2150 & 0.3603 & 0.1605 & 0.2116 & 405.78& \\
 & seqVNS & 27 & 23 & 13 & 12 & ($14,0_{(12)}$) & ($11,0_{(11)}$) & 22854.55 & 0.0406 & $\mathbf{0.1603}$ & 0.0068 & 0.2077 & 0.3053 & 0.1661 & 0.1692 & 1.51& 99.63\%\\
 & CSM & 45 & 5 & 13 & 12 & ($32,0_{(12)}$) & ($0_{(12)}$) & 29851.62 & 0.0406 & 0.1605 & 0.0052 & $\mathbf{0.2063}$ & 0.2733 & 0.1652 & 0.1667 & 406.89& \\
 & seqVNS & 45 & 5 & 13 & 12 & ($32,0_{(12)}$) & ($0_{(12)}$) & 29851.62 & 0.0406 & 0.1605 & 0.0052 & $\mathbf{0.2063}$ & 0.2733 & 0.1652 & 0.1667 & 2.59& 99.36\% \\
\hline
\end{tabular}%
}
\end{sidewaystable}

\begin{sidewaystable}
\centering
\tiny
\caption{ Optimal allocations and designs for the Weibull distribution when $N$ = 20, $h=2$, $k=3$, $X=(-0.5,0,0.5)$, and $\alpha=0.75$}
\resizebox{\textheight}{!}{%
\begin{tabular}{lllllllllllllllllllll}
\hline

 & \multirow{2}{*}{Method} & \multirow{2}{*}{$n_1$} & \multirow{2}{*}{$n_2$} & \multirow{2}{*}{$n_3$} & \multirow{2}{*}{$m_1$} & \multirow{2}{*}{$m_2$} & \multirow{2}{*}{$m_3$}  & \multirow{2}{*}{$R_1$} & \multirow{2}{*}{$R_2$} & \multirow{2}{*}{$R_3$} & \multirow{2}{*}{D-optimal} & \multirow{2}{*}{Var($\hat{\beta}_0$)} & \multirow{2}{*}{Var($\hat{\beta}_1$)} & \multirow{2}{*}{Var($\hat{\sigma}$)} & \multirow{2}{*}{A-optimal} & \multicolumn{3}{c}{V-optimal} & CPU & \multirow{2}{*}{\% Gain}\\\cline{17-19}

 &  &  &  &  &  &  &  &  &  &  &  & & &  & &  Var($\hat{t}_{0.05}$) & Var($\hat{t}_{0.5}$) & Var($\hat{t}_{0.95}$)  & Time & \\\hline

\parbox[t]{2mm}{\multirow{12}{*}{\rotatebox[origin=c]{90}{Settings 1}}} & CSM & 3 & 3 & 14 & 3 & 3 & 4 & ($0_{(3)}$) & ($0_{(3)}$) & ($10,0_{(3)}$) & $\mathbf{915.52}$ & 0.1026 & 0.5850 & 0.0188 & 0.7064 & 1.1816 & 0.6181 & 0.6378 & 1.12 & \\
 & seqVNS & 3 & 3 & 14 & 3 & 3 & 4 & ($0_{(3)}$) & ($0_{(3)}$) & ($10,0_{(3)}$) & $\mathbf{915.52}$ & 0.1026 & 0.5850 & 0.0188 & 0.7064 & 1.1816 & 0.6181 & 0.6378 & 0.04 & 96.27\% \\
 & CSM & 6 & 6 & 8 & 3 & 3 & 4 & ($1_{(3)}$) & ($1_{(3)}$) & ($1_{(4)}$) & 502.89 & 0.1040 & $\mathbf{0.5797}$ & 0.0343 & 0.7180 & 1.3443 & 0.5952 & 0.7867 & 1.08 & \\
& seqVNS & 6 & 5 & 9 & 3 & 3 & 4 & ($3,0_{(2)}$) & ($2,0_{(2)}$) & ($5,0_{(3)}$) & 810.44 & 0.1016 & $\mathbf{0.5797}$ & 0.0213 & 0.7026 & 1.1950 & 0.6079 & 0.6581 & 0.03 & 97.58\% \\
 & CSM & 3 & 13 & 4 & 3 & 3 & 4 & ($0_{(3)}$) & ($10,0_{(2)}$) & ($0_{(4)}$) & 912.35 & 0.1023 & 0.5798 & 0.0189 & $\mathbf{0.7009}$ & 1.1664 & 0.6128 & 0.6393 & 1.30 & \\
 & seqVNS & 3 & 13 & 4 & 3 & 3 & 4 & ($0_{(3)}$) & ($10,0_{(2)}$) & ($0_{(4)}$) & 912.35 & 0.1023 & 0.5798 & 0.0189 & $\mathbf{0.7009}$ & 1.1664 & 0.6128 & 0.6393 & 0.03 & 97.37\% \\
\hline 
\end{tabular}%
}
\end{sidewaystable}

\begin{sidewaystable}
\centering
\tiny
\caption{ Optimal allocations and designs for the Weibull distribution when $N$ = 30, $h=2$, $k=3$, $X=(-0.5,0,0.5)$, and $\alpha=0.75$}
\resizebox{\textheight}{!}{%
\begin{tabular}{llp{.01 \columnwidth}p{.01 \columnwidth}p{.01 \columnwidth}p{.01 \columnwidth}p{.01 \columnwidth}p{.01 \columnwidth}lllllllllllll} 
\hline
                                                       
 & \multirow{2}{*}{Method} & \multirow{2}{*}{$n_1$} & \multirow{2}{*}{$n_2$} & \multirow{2}{*}{$n_3$} & \multirow{2}{*}{$m_1$} & \multirow{2}{*}{$m_2$} & \multirow{2}{*}{$m_3$}  & \multirow{2}{*}{$R_1$} & \multirow{2}{*}{$R_2$} & \multirow{2}{*}{$R_3$} & \multirow{2}{*}{D-optimal} & \multirow{2}{*}{Var($\hat{\beta}_0$)} & \multirow{2}{*}{Var($\hat{\beta}_1$)} & \multirow{2}{*}{Var($\hat{\sigma}$)} & \multirow{2}{*}{A-optimal} & \multicolumn{3}{c}{V-optimal} & CPU & \multirow{2}{*}{\% Gain}\\\cline{17-19}

 &  &  &  &  &  &  &  &  &  &  &  & & &  & &  Var($\hat{t}_{0.05}$) & Var($\hat{t}_{0.5}$) & Var($\hat{t}_{0.95}$)  & Time & \\\hline
 
\parbox[t]{2mm}{\multirow{12}{*}{\rotatebox[origin=c]{90}{Settings 1}}} & CSM & 5 & 20 & 5 & 5 & 5 & 5 & ($0_{(5)}$) & ($15,0_{(4)}$) & ($0_{(5)}$) & $\mathbf{3186.77}$ & 0.0675 & 0.0400 & 0.0118& 0.4793 & 0.7695 & 0.4141 & 0.4244 & 24.51& \\
 & seqVNS & 5 & 20 & 5 & 5 & 5 & 5 & ($0_{(5)}$) & ($15,0_{(4)}$) & ($0_{(5)}$) & $\mathbf{3186.77}$ & 0.0675 & 0.0400 & 0.0118& 0.4793 & 0.7695 & 0.4141 & 0.4244 & 0.1&99.58\% \\
 & CSM & 11 & 8 & 11 & 5 & 5 & 5 & ($4,1_{(2)},0_{(2)}$) & ($3,0_{(4)}$) & ($4,1_{(2)},0_{(2)}$) & 2574.29 & 0.0667 & $\mathbf{0.4000}$ & 0.0146 & 0.4813 & 0.8030 & 0.4082 & 0.4464 & 22.74& \\
 & seqVNS & 5 & 20 & 5 & 5 & 5 & 5 & ($0_{(5)}$) & ($0_{(4),15}$) & ($0_{(5)}$) & 1968.19 & 0.0670 & $\mathbf{0.4000}$ & 0.0191 & 0.4860 & 0.8611 & 0.4032 & 0.4861 & 0.05 & 99.78\% \\
 & CSM & 5 & 20 & 5 & 5 & 5 & 5 & ($0_{(5)}$) & ($15,0_{(4)}$) & ($0_{(5)}$) & 3186.76 & 0.0675 & 0.4000 & 0.0118 & $\mathbf{0.4793}$ & 0.7695 & 0.4141 & 0.4244 & 22.62& \\
 & seqVNS & 5 & 20 & 5 & 5 & 5 & 5 & ($0_{(5)}$) & ($15,0_{(4)}$) & ($0_{(5)}$) & 3186.76 & 0.0675 & 0.4000 & 0.0118 & $\mathbf{0.4793}$ & 0.7695 & 0.4141 & 0.4244 & 0.10 & 99.56\% \\
\hline 
\end{tabular}%
}
\end{sidewaystable}

\begin{sidewaystable}
\centering
\tiny
\caption{ Optimal allocations and designs for the Weibull distribution when $N$ = 40, $h=2$, $k=3$, $X=(-0.5,0,0.5)$, and $\alpha=0.75$}
\resizebox{\textheight}{!}{%
\begin{tabular}{lllllllllllllllllllll}
\hline
                                                       
 & \multirow{2}{*}{Method} & \multirow{2}{*}{$n_1$} & \multirow{2}{*}{$n_2$} & \multirow{2}{*}{$n_3$} & \multirow{2}{*}{$m_1$} & \multirow{2}{*}{$m_2$} & \multirow{2}{*}{$m_3$}  & \multirow{2}{*}{$R_1$} & \multirow{2}{*}{$R_2$} & \multirow{2}{*}{$R_3$} & \multirow{2}{*}{D-optimal} & \multirow{2}{*}{Var($\hat{\beta}_0$)} & \multirow{2}{*}{Var($\hat{\beta}_1$)} & \multirow{2}{*}{Var($\hat{\sigma}$)} & \multirow{2}{*}{A-optimal} & \multicolumn{3}{c}{V-optimal} & CPU & \multirow{2}{*}{\% Gain}\\\cline{17-19}

 &  &  &  &  &  &  &  &  &  &  &  & & &  & &  Var($\hat{t}_{0.05}$) & Var($\hat{t}_{0.5}$) & Var($\hat{t}_{0.95}$)  & Time & \\\hline

\parbox[t]{2mm}{\multirow{12}{*}{\rotatebox[origin=c]{90}{Settings 1}}} & CSM & 6 & 6 & 28 & 6 & 6 & 8 & ($0_{(6)}$) & ($0_{(6)}$) & ($20,0_{(7)}$) & $\mathbf{8186.83}$ & 0.0516 & 0.2907 & 0.0084 & 0.3507 & 0.5705 & 0.3093 & 0.3130 & 364.16& \\
 & seqVNS & 6 & 6 & 28 & 6 & 6 & 8 & ($0_{(6)}$) & ($0_{(6)}$) & ($20,0_{(7)}$) & $\mathbf{8186.83}$ & 0.0516 & 0.2907 & 0.0084 & 0.3507 & 0.5705 & 0.3093 & 0.3130 & 0.35& 99.90\% \\
 & CSM & 12 & 12 & 16 & 6 & 6 & 8 & ($3_{(2)},0_{(4)}$) & ($3_{(2)},0_{(4)}$) & ($3_{(2)},2,0_{(5)}$) & 6395.09 & 0.0508 & $\mathbf{0.2899}$ & 0.0108 & 0.3515 & 0.6003 & 0.3039 & 0.3299 & 350.24 &\\
 & seqVNS & 12 & 12 & 16 & 6 & 6 & 8 & ($3_{(2)},0_{(4)}$) & ($3_{(2)},0_{(4)}$) & ($3_{(2)},2,0_{(5)}$) & 6395.09 & 0.0508 & $\mathbf{0.2899}$ & 0.0108 & 0.3515 & 0.6003 & 0.3039 & 0.3299 & 0.28 & 99.92\% \\
 & CSM & 6 & 26 & 8 & 6 & 6 & 8 & ($0_{(6)}$) & ($20,0_{(5)}$) & ($0_{(8)}$) & 8124.92 & 0.0514 & 0.2899 & 0.0085 & $\mathbf{0.3498}$ & 0.5680 & 0.3081 & 0.3137 & 345.56& \\
 & seqVNS & 6 & 26 & 8 & 6 & 6 & 8 & ($0_{(6)}$) & ($20,0_{(5)}$) & ($0_{(8)}$) & 8124.92 & 0.0514 & 0.2899 & 0.0085 & $\mathbf{0.3498}$ & 0.5680 & 0.3081 & 0.3137 & 0.26&99.93\% \\
\hline 
\end{tabular}%
}
\end{sidewaystable}

\begin{sidewaystable}
\centering
\tiny
\caption{ Optimal allocations and designs for the Weibull distribution when $N$ = 50, $h=2$, $k=3$, $X=(-0.5,0,0.5)$, and $\alpha=0.75$}
\resizebox{\textheight}{!}{%
\begin{tabular}{lllllllllllllllllllll}
\hline
                                                       
 & \multirow{2}{*}{Method} & \multirow{2}{*}{$n_1$} & \multirow{2}{*}{$n_2$} & \multirow{2}{*}{$n_3$} & \multirow{2}{*}{$m_1$} & \multirow{2}{*}{$m_2$} & \multirow{2}{*}{$m_3$}  & \multirow{2}{*}{$R_1$} & \multirow{2}{*}{$R_2$} & \multirow{2}{*}{$R_3$} & \multirow{2}{*}{D-optimal} & \multirow{2}{*}{Var($\hat{\beta}_0$)} & \multirow{2}{*}{Var($\hat{\beta}_1$)} & \multirow{2}{*}{Var($\hat{\sigma}$)} & \multirow{2}{*}{A-optimal} & \multicolumn{3}{c}{V-optimal} & CPU & \multirow{2}{*}{\% Gain}\\\cline{17-19}

 &  &  &  &  &  &  &  &  &  &  &  & & &  & &  Var($\hat{t}_{0.05}$) & Var($\hat{t}_{0.5}$) & Var($\hat{t}_{0.95}$)  & Time & \\\hline

\parbox[t]{2mm}{\multirow{12}{*}{\rotatebox[origin=c]{90}{Settings 1}}} & CSM & 10 & 35 & 5 & 10 & 10 & 5 & ($0_{(10)}$) & ($25,0_{(9)}$) & ($0_{(5)}$) & $\mathbf{13425.92}$ & 0.0435 & 0.2858 & 0.0065 & 0.3358 & 0.4819 & 0.2804 & 0.2835 & 3734.11 & \\
 & seqVNS & 10 & 35 & 5 & 10 & 10 & 5 & ($0_{(10)}$) & ($25,0_{(9)}$) & ($0_{(5)}$) & $\mathbf{13425.92}$ & 0.0435 & 0.2858 & 0.0065 & 0.3358 & 0.4819 & 0.2804 & 0.2835 & 0.90& 99.98\%\\
 & CSM & 25 & 10 & 15 & 10 & 10 & 5 & ($9,6,0_{(8)}$) & ($0_{(10)}$) & ($10,0_{(4)}$) & 11848.83 & 0.0432 & $\mathbf{0.2857}$ & 0.0074 & 0.3363 & 0.4982 & 0.2793 & 0.2881 & 3739.39& \\
 & seqVNS & 28 & 11 & 11 & 10 & 10 & 5 & ($18,0_{(9)}$) & ($1,0_{(9)}$) & ($6,0_{(4)}$) & 12524.54 & 0.0434 & $\mathbf{0.2857}$ & 0.0070 & 0.3361 & 0.4910 & 0.2798 & 0.2859 & 0.81 &99.98\%\\
 & CSM & 10 & 35 & 5 & 10 & 10 & 5 & ($0_{(10)}$) & ($25,0_{(9)}$) & ($0_{(5)}$) & 13425.92 & 0.0435 & 0.2858 & 0.0065 & $\mathbf{0.3358}$ & 0.4819 & 0.2804 & 0.2835 & 3744.77 &\\
 & seqVNS & 10 & 35 & 5 & 10 & 10 & 5 & ($0_{(10)}$) & ($25,0_{(9)}$) & ($0_{(5)}$) & 13425.92 & 0.0435 & 0.2858 & 0.0065 & $\mathbf{0.3358}$ & 0.4819 & 0.2804 & 0.2835 & 0.90& 99.98\%\\
\hline 
\end{tabular}%
}
\end{sidewaystable}

\begin{sidewaystable}[htbp]
	\centering
	\tiny
	\caption{ Optimal allocations and designs for the Weibull distribution when $N$ = 20, $h=2$, $k=4$, $X=(-1,-0.5,0.5,1)$, and $\alpha=0.75$}
	\resizebox{\textheight}{!}{%
		\begin{tabular}{llllllllllllllllllllllll}
			\hline
			
			&\multirow{2}{*}{Method} &\multirow{2}{*}{$n_1$} & \multirow{2}{*}{$n_2$} & \multirow{2}{*}{$n_3$} & \multirow{2}{*}{$n_4$} & \multirow{2}{*}{$m_1$} & \multirow{2}{*}{$m_2$} & \multirow{2}{*}{$m_3$} & \multirow{2}{*}{$m_4$} & \multirow{2}{*}{$R_1$} & \multirow{2}{*}{$R_2$} & \multirow{2}{*}{$R_3$} & \multirow{2}{*}{$R_4$}  & \multirow{2}{*}{D-optimal} & \multirow{2}{*}{Var($\hat{\beta}_0$)} & \multirow{2}{*}{Var($\hat{\beta}_1$)} & \multirow{2}{*}{Var($\hat{\sigma}$)} & \multirow{2}{*}{A-optimal} & \multicolumn{3}{c}{V-optimal} & CPU  & \multirow{2}{*}{\% Gain} \\\cline{20-22}
			
			& & &  & &  &  &  &  &  &  &  &  &   &  &  &  &  &  &  Var($\hat{t}_{0.05}$) & Var($\hat{t}_{0.5}$) & Var($\hat{t}_{0.95}$)  & Time & \\\hline
			
			\parbox[t]{2mm}{\multirow{12}{*}{\rotatebox[origin=c]{90}{Settings 1}}} & CSM & 2 & 2 & 2 & 14 & 2 & 2 & 2 & 4 & ($0_{(2)}$) & ($0_{(2)}$) & ($0_{(2)}$) & ($10,0_{(3)}$) & $\mathbf{3508.41}$ & 0.1074 & 0.1527 & 0.0188 & 0.2789 & 1.5954 & 0.8363 & 0.8575 & 3.23 &\\
			& seqVNS & 2 & 2 & 2 & 14 & 2 & 2 & 2 & 4 & ($0_{(2)}$) & ($0_{(2)}$) & ($0_{(2)}$) & ($10,0_{(3)}$) & $\mathbf{3508.41}$ & 0.1074 & 0.1527 & 0.0188 & 0.2789 & 1.5954 & 0.8363 & 0.8575 & 0.04 & 98.88\% \\
			& CSM & 2 & 6 & 6 & 6 & 2 & 2 & 2 & 4 & ($0_{(2)}$) & ($4,0$) & ($4,0$) & ($2,0_{(3)}$) & 2988.20 & 0.1062 & $\mathbf{0.1515}$ & 0.0221 & 0.2798 & 1.6166 & 0.8194 & 0.8973 & 3.12 & \\
			& seqVNS & 2 & 6 & 6 & 6 & 2 & 2 & 2 & 4 & ($0_{(2)}$) & ($4,0$) & ($4,0$) & ($2,0_{(3)}$) & 2988.20 & 0.1062 & $\mathbf{0.1515}$ & 0.0221 & 0.2798 & 1.6166 & 0.8194 & 0.8973 & 0.02 & 99.49\% \\
			& CSM & 2 & 2 & 12 & 4 & 2 & 2 & 2 & 4 & ($0_{(2)}$) & ($0_{(2)}$) & ($10,0$) & ($0_{(4)}$) & 3438.87 & 0.1070 & 0.1517 & 0.0192 & $\mathbf{0.2779}$ & 1.5836 & 0.8297 & 0.8630 & 3.35 &\\
\hline 
		\end{tabular}%
	}
	\end{sidewaystable}

\begin{sidewaystable}
\centering
\tiny
\caption{ Optimal allocations and designs for the Weibull distribution when $N$ = 30, $h=2$, $k=4$, $X=(-1,-0.5,0.5,1)$, and $\alpha=0.75$}
\resizebox{\textheight}{!}{%
\begin{tabular}{llllllllllllllllllllllll}
\hline

			&\multirow{2}{*}{Method} &\multirow{2}{*}{$n_1$} & \multirow{2}{*}{$n_2$} & \multirow{2}{*}{$n_3$} & \multirow{2}{*}{$n_4$} & \multirow{2}{*}{$m_1$} & \multirow{2}{*}{$m_2$} & \multirow{2}{*}{$m_3$} & \multirow{2}{*}{$m_4$} & \multirow{2}{*}{$R_1$} & \multirow{2}{*}{$R_2$} & \multirow{2}{*}{$R_3$} & \multirow{2}{*}{$R_4$}  & \multirow{2}{*}{D-optimal} & \multirow{2}{*}{Var($\hat{\beta}_0$)} & \multirow{2}{*}{Var($\hat{\beta}_1$)} & \multirow{2}{*}{Var($\hat{\sigma}$)} & \multirow{2}{*}{A-optimal} & \multicolumn{3}{c}{V-optimal} & CPU  & \multirow{2}{*}{\% Gain} \\\cline{20-22}
			
			& & &  & &  &  &  &  &  &  &  &  &   &  &  &  &  &  &  Var($\hat{t}_{0.05}$) & Var($\hat{t}_{0.5}$) & Var($\hat{t}_{0.95}$)  & Time & \\\hline

\parbox[t]{2mm}{\multirow{12}{*}{\rotatebox[origin=c]{90}{Settings 1}}} & CSM & 4 & 19 & 4 & 3 & 4 & 4 & 4 & 3 & ($0_{(4)}$) & ($15,0_{(3)}$) & ($0_{(4)}$) & ($0_{(3)}$) & $\mathbf{11282.22}$ & 0.0680 & 0.1121 & 0.0119 & 0.1920 & 1.0468 & 0.5680 & 0.5817 & 89.62 &\\
 & seqVNS & 4 & 19 & 4 & 3 & 4 & 4 & 4 & 3 & ($0_{(4)}$) & ($15,0_{(3)}$) & ($0_{(4)}$) & ($0_{(3)}$) & $\mathbf{11282.22}$ & 0.0680 & 0.1121 & 0.0119 & 0.1920 & 1.0468 & 0.5680 & 0.5817 & 0.07 &  99.92\%\\
 & CSM & 8 & 8 & 8 & 6 & 4 & 4 & 4 & 3 & ($1_{(4)}$) & ($1_{(4)}$) & ($1_{(4)}$) & ($1_{(3)}$) & 5859.75 & 0.0688 & $\mathbf{0.1119}$ & 0.0229 & 0.2036 & 1.2153 & 0.5494 & 0.7196 & 91.21& \\
 & seqVNS & 13 & 4 & 6 & 7 & 4 & 4 & 4 & 3 & ($9,0_{(3)}$) & ($0_{(4)}$) & ($2,0_{(3)}$) & ($4,0_{(2)}$) & 10116.06 & 0.0675 & $\mathbf{0.1119}$ & 0.0132 & 0.1927 & 1.0678 & 0.5632 & 0.5950 & 0.06 & 99.93\% \\
 & CSM & 4 & 19 & 4 & 3 & 4 & 4 & 4 & 3 & ($0_{(4)}$) & ($15,0_{(3)}$) & ($0_{(4)}$) & ($0_{(3)}$) & 11282.22 & 0.0680 & 0.1121 & 0.0119 & $\mathbf{0.1920}$ & 1.0468 & 0.5680 & 0.5817 & 85.07 & \\
\hline 
\end{tabular}%
}
\end{sidewaystable}

\begin{sidewaystable}
\centering
\tiny
\caption{ Optimal allocations and designs for the Weibull distribution when $N$ = 40, $h=2$, $k=3$, $X=(-0.5,0,0.5)$, and $\alpha=0.55$}
\resizebox{\textheight}{!}{%
\begin{tabular}{lllllllllllllllllllll}
\hline

 & \multirow{2}{*}{Method} & \multirow{2}{*}{$n_1$} & \multirow{2}{*}{$n_2$} & \multirow{2}{*}{$n_3$} & \multirow{2}{*}{$m_1$} & \multirow{2}{*}{$m_2$} & \multirow{2}{*}{$m_3$}  & \multirow{2}{*}{$R_1$} & \multirow{2}{*}{$R_2$} & \multirow{2}{*}{$R_3$} & \multirow{2}{*}{D-optimal} & \multirow{2}{*}{Var($\hat{\beta}_0$)} & \multirow{2}{*}{Var($\hat{\beta}_1$)} & \multirow{2}{*}{Var($\hat{\sigma}$)} & \multirow{2}{*}{A-optimal} & \multicolumn{3}{c}{V-optimal} & CPU & \multirow{2}{*}{\% Gain}\\\cline{17-19}

 &  &  &  &  &  &  &  &  &  &  &  & & &  & &  Var($\hat{t}_{0.05}$) & Var($\hat{t}_{0.5}$) & Var($\hat{t}_{0.95}$)  & Time & \\\hline

\parbox[t]{2mm}{\multirow{12}{*}{\rotatebox[origin=c]{90}{Settings 1}}} & CMS & 12 & 16 & 12 & 12 & 12 & 12 & ($0_{(12)}$) & ($4,0_{(11)}$) & ($0_{(12)}$) & $\mathbf{16124.74}$ & 0.0299 & 0.1667 & 0.0134 & 0.2100 & 0.6237 & 0.1904 & 0.1861 & 0.25& \\
  & seqVNS & 12 & 16 & 12 & 12 & 12 & 12 & ($0_{(12)}$) & ($4,0_{(11)}$) & ($0_{(12)}$) & $\mathbf{16124.74}$ & 0.0299 & 0.1667 & 0.0134 & 0.2100 & 0.6237 & 0.1904 & 0.1861 & 0.29& -15.40\% \\
  & CMS & 13 & 14 & 13 & 12 & 12 & 12 & ($1,0_{(11)}$) & ($2,0_{(11)}$) & ($1,0_{(11)}$) & 16001.97 & 0.0299 & $\mathbf{0.1667}$ & 0.0135 & 0.2101 & 0.6265 & 0.1904 & 0.1864 & 0.25& \\
  & seqVNS & 13 & 14 & 13 & 12 & 12 & 12 & ($1,0_{(11)}$) & ($0_{(11)},2$) & ($1,0_{(11)}$) & 13752.08 & 0.0295 & $\mathbf{0.1667}$ & 0.0157 & 0.2118 & 0.6789 & 0.1893 & 0.1946 & 0.22&10.91\% \\
  & CMS & 12 & 16 & 12 & 12 & 12 & 12 & ($0_{(12)}$) & ($4,0_{(11)}$) & ($0_{(12)}$) & 16124.74 & 0.0299 & 0.1667 & 0.0134 & $\mathbf{0.2100}$ & 0.6237 & 0.1904 & 0.1861 & 0.28 &\\
  & seqVNS & 12 & 16 & 12 & 12 & 12 & 12 & ($0_{(12)}$) & ($4,0_{(11)}$) & ($0_{(12)}$) & 16124.74 & 0.0299 & 0.1667 & 0.0134 & $\mathbf{0.2100}$ & 0.6237 & 0.1904 & 0.1861 & 0.29 & -5.58\%\\
\hline 
\end{tabular}%
}
\end{sidewaystable}

\begin{sidewaystable}
\centering
\tiny
\caption{ Optimal allocations and designs for the Weibull distribution when $N$ = 40, $h=2$, $k=4$, $X=(-1,-0.5,0.5,1)$, and $\alpha=0.55$}
\resizebox{\textheight}{!}{%
\begin{tabular}{llllllllllllllllllllllll}
\hline

			&\multirow{2}{*}{Method} &\multirow{2}{*}{$n_1$} & \multirow{2}{*}{$n_2$} & \multirow{2}{*}{$n_3$} & \multirow{2}{*}{$n_4$} & \multirow{2}{*}{$m_1$} & \multirow{2}{*}{$m_2$} & \multirow{2}{*}{$m_3$} & \multirow{2}{*}{$m_4$} & \multirow{2}{*}{$R_1$} & \multirow{2}{*}{$R_2$} & \multirow{2}{*}{$R_3$} & \multirow{2}{*}{$R_4$}  & \multirow{2}{*}{D-optimal} & \multirow{2}{*}{Var($\hat{\beta}_0$)} & \multirow{2}{*}{Var($\hat{\beta}_1$)} & \multirow{2}{*}{Var($\hat{\sigma}$)} & \multirow{2}{*}{A-optimal} & \multicolumn{3}{c}{V-optimal} & CPU  & \multirow{2}{*}{\% Gain} \\\cline{20-22}
			
			& & &  & &  &  &  &  &  &  &  &  &   &  &  &  &  &  &  Var($\hat{t}_{0.05}$) & Var($\hat{t}_{0.5}$) & Var($\hat{t}_{0.95}$)  & Time & \\\hline

\parbox[t]{2mm}{\multirow{12}{*}{\rotatebox[origin=c]{90}{Settings 1}}} & CSM & 9 & 9 & 13 & 9 & 9 & 9 & 9 & 9 & ($0_{(9)}$) & ($0_{(9)}$) & ($4,0_{(8)}$) & ($0_{(9)}$) & $\mathbf{59900.19}$ & 0.0299 & 0.0444 & 0.0135 & 0.0879 & 0.8362 & 0.2539 & 0.2486 & 0.50 &\\
  & seqVNS & 9 & 9 & 13 & 9 & 9 & 9 & 9 & 9 & ($0_{(9)}$) & ($0_{(9)}$) & ($4,0_{(8)}$) & ($0_{(9)}$) & $\mathbf{59900.19}$ & 0.0299 & 0.0444 & 0.0135 & 0.0879 & 0.8362 & 0.2539 & 0.2486 & 0.19& 61.49\%\\
  & CSM & 11 & 9 & 9 & 11 & 9 & 9 & 9 & 9 & ($2,0_{(8)}$) & ($0_{(9)}$) & ($0_{(9)}$) & ($2,0_{(8)}$) & 59447.91 & 0.0299 & $\mathbf{0.0444}$ & 0.0136 & 0.0880 & 0.8398 & 0.2539 & 0.2490 & 0.40& \\
  & seqVNS & 11 & 9 & 9 & 11 & 9 & 9 & 9 & 9 & ($2,0_{(8)}$) & ($0_{(9)}$) & ($0_{(9)}$) & ($2,0_{(8)}$) & 59447.91 & 0.0299 & $\mathbf{0.0444}$ & 0.0136 & 0.0880 & 0.8398 & 0.2539 & 0.2490 & 0.15&63.24\% \\
  & CSM & 9 & 9 & 13 & 9 & 9 & 9 & 9 & 9 & ($0_{(9)}$) & ($0_{(9)}$) & ($4,0_{(8)}$) & ($0_{(9)}$) & 59900.19 & 0.0299 & 0.0444 & 0.0135 &$\mathbf{0.0879}$ & 0.8362 & 0.2539 & 0.2486 & 0.41& \\
\hline 
\end{tabular}%
}
\end{sidewaystable}

\begin{sidewaystable}
	\centering
	\tiny
	\caption{Optimal designs for different initial input designs}
	\resizebox{\textheight}{!}{%
		\begin{tabular}{lllllllllllllll}\hline
			
			\multirow{2}{*}{Setting} &   & Initial &  &&  & Final &  & \multirow{2}{*}{D-Optimal} &  \multirow{2}{*}{Var($\hat{\beta}_1$)} & \multirow{2}{*}{A-Optimal} & \multicolumn{3}{c}{V-Optimal}   & CPU \\\cline{12-14}\cline{2-4}\cline{6-8}
			
			& $R_1$ & $R_2$ & $R_3$ && $R_1$&$R_2$ &$R_3$ & & & & Var($\hat{t}_{0.05}$) & Var($\hat{t}_{0.5}$) & Var($\hat{t}_{0.95}$)&  Time \\
			
			\hline
			
			\parbox[t]{2mm}{\multirow{24}{*}{\rotatebox[origin=c]{90}{Settings 1}}}& ($0_{(10)}$) & ($1,2,6,3,2,5,2,1,5,3$) &($0_{(10)}$)	&&($0_{(10)}$)	&($30,0_{(9)}$)&	($0_{(10)}$)& $\mathbf{28129.51}$	 & 0.2000	& 0.23924 &	0.3740 & 0.2077 & 0.2095	& 1.37\\
			& ($0_{(10)}$)&	($1_{(2)},0,4,2,5,4,6,4,3$)&	($0_{(10)}$)	&&($0_{(10)}$)&	($30,0_{(9)}$)	&($0_{(10)}$)& $\mathbf{28129.51}$ &	0.2000 & 0.2392 &	0.3740 & 0.2077 &	0.2095 &	1.46 \\
			&($0_{(10)}$)&($5,4,5,3,1,2,1,4,2,3$)&	($0_{(10)}$)	&&($0_{(10)}$)&	($30,0_{(9)}$)&	($0_{(10)}$)&	$\mathbf{28129.51}$&	0.2000&	0.2392&	0.3740&	0.2077&	0.2095&	1.37\\
			&($0_{(10)}$)&	($3,4,3_{(2)},2,4_{(2)},2,1,4$)&	($0_{(10)}$) &&	($0_{(10)}$)&	($30,0_{(9)}$)&	($0_{(10)}$)&	$\mathbf{28129.51}$&	0.2000&	0.2392&	0.3740&	0.2077&	0.2095&	1.33\\
			
			&($0,1_{(3)},0,2,0_{(2)},2,0$)&	($1,3,2,0,2,0,2_{(4)}$)&	($0_{(2)},1_{(2)},0,1_{(2)},2,0,1$)&&	($7,0_{(9)}$)&	($1,3,2,0,2,0,2_{(4)}$)&	($7,0_{(9)}$)&	19811.29&	$\mathbf{0.2000}$&	0.2409 & 0.4025&	0.2033&	0.2266&	0.94\\
			&($0,1_{(3)},0,1,0,2,1,0$)&	($2_{(2)},1_{(2)},2,3,2_{(2)},1,0$)&	($1_{(4)},0,1,0,1_{(2)},0$)&&	($7,0_{(9)}$)&	($2_{(2)},1_{(2)},2,3,2_{(2)},1,0$)&	($7,0_{(9)}$)&	20550.01&	$\mathbf{0.2000}$&	0.2407&	0.3999&	0.2038&	0.2240&	0.95\\
\hline   
		\end{tabular}%
	}
\end{sidewaystable}

\begin{sidewaystable}
	\centering
	\tiny
	\caption{Continuation}
	\resizebox{\textheight}{!}{%
		\begin{tabular}{lllllllllllllll}\hline
			
			\multirow{2}{*}{Setting} &   & Initial &  &&  & Final &  & \multirow{2}{*}{D-Optimal} &  \multirow{2}{*}{Var($\hat{\beta}_1$)} & \multirow{2}{*}{A-Optimal} & \multicolumn{3}{c}{V-Optimal}   & CPU \\\cline{12-14}\cline{2-4}\cline{6-8}
			
			& $R_1$ & $R_2$ & $R_3$ && $R_1$&$R_2$ &$R_3$ & & & & Var($\hat{t}_{0.05}$) & Var($\hat{t}_{0.5}$) & Var($\hat{t}_{0.95}$)&  Time \\

			\hline
			\parbox[t]{2mm}{\multirow{24}{*}{\rotatebox[origin=c]{90}{Settings 3}}}&
			($0,2,0_{(3)},1,0,3,0_{(2)},1$)&	($0,2_{(3)},3,2_{(2)},1$)&	($1,0_{(3)},1,0,3,0,1_{(2)},2$)&&	($7,0_{(10)}$)&	($14,0_{(7)}$)&	($9,0_{(10)}$)&	$\mathbf{28126.67}$&	0.1818&	0.2214&	0.3754&	0.1980&	0.2030&	1.34\\
			&($0_{(2)},1_{(3)},0,1,0,2,0,1$)&	($1_{(4)},3,1,4,2$)&	($0_{(2)},2_{(2)},1,2,0,1,0,1,0$)&&	($7,0_{(10)}$)&	($14,0_{(7)}$)&	($9,0_{(10)}$)&	$\mathbf{28126.67}$&	0.1818&	0.2214&	0.3754&	0.1980&	0.2030&	1.40\\
			&($0_{(2)},2,1,0,2,0,1,0,1,0$)&	($3,1_{(5)},2,4$)&	($0,2_{(2)},3,0_{(2)},1,0_{(2)},1,0$)&&	($7,0_{(10)}$)&	($14,0_{(7)}$)&	($9,0_{(10)}$)&	$\mathbf{28126.67}$&	0.1818&	0.2214&	0.3754&	0.1980&	0.2030&	1.25\\
			&($3,1_{(2)},0_{(7)},2$)&	($2,1,3_{(2)},1_{(3)},2$)&	($0,3,1,0_{(2)},1_{(2)},0,1,2,0$)&&	($7,0_{(10)}$)&	($14,0_{(7)}$)&	($9,0_{(10)}$)&	$\mathbf{28126.67}$&	0.1818&	0.2214&	0.3754&	0.1980&	0.2030&	1.24\\
			
			&($0_{(2)},1_{(3)},2,1,0,1_{(3)}$)&	($1,2,1,3_{(2)},0,2,0$)&	($1_{(2)},0,1,0,1,2_{(2)},0,1,0$)&&	($9,0_{(10)}$)&	($1,2,1,3_{(2)},0,2,0$)&	($9,0_{(10)}$)&	24091.81&	$\mathbf{0.1818}$&	0.2221&	0.3855&	0.1955&	0.2110&	1.09\\
			&($1,2_{(2)},0_{(2)},1_{(2)},0,2,0_{(2)}$)&	($3,0,1_{(2)},0,3,2_{(2)}$)&	($1,0,1,2,0_{(3)},2,0,2,1$)&&	($9,0_{(10)}$)&	($3,0,1_{(2)},0,3,2_{(2)}$)&	($9,0_{(10)}$)&	23611.20&	$\mathbf{0.1818}$&	0.2222&	0.3854&	0.1950&	0.2128&	1.14\\
\hline   
		\end{tabular}%
	}
\end{sidewaystable}

\end{document}